\documentclass[runningheads]{llncs}
\usepackage[T1]{fontenc}
\usepackage{newtxtext}       %
\usepackage[varvw]{newtxmath}       

\usepackage{amsmath}

\usepackage{graphicx}
\begin{document}
\title{Security of Key Distribution Systems Cloaked by Quantum Noise}
%
%
\author{Geraldo A. Barbosa \inst{1} \orcidID{0000-0002-0442-2978} }
\authorrunning{Geraldo A. Barbosa}
%
\institute{KeyBITS Encryption Technologies LLC, Reston VA 20190, USA
\email{geraldoabarbosa@keybits.tech}\\
\url{} }
\maketitle              
\begin{abstract}
This paper discusses fundamental differences between security key distribution systems using mesoscopic states of light as signal carriers and its digital counterpart, in which digital noise is added to the signals, intending to mimic the quantum noise in the light carrier of the optical system. Statistical cryptanalysis of the Digital Key Distribution System Cloaked by Quantum Noise is described and contrasted with the optical system.

.
\end{abstract}
%
%
%


\section{Introduction}

Security of transmitted data has been of upmost importance across the history. There are multiple and various types of difficulties involved in achieving a secure system, making this task quite elusive \cite{kahn}. Most recently, the insertion of quantum computing added to the difficulties and opportunities. Quantum Key Distribution technologies, exploiting quantum properties,  gives unconditional security. Using one-time pad (OTP) encryption with keys produced by QKD yields perfect secrecy for transmitted data.  

But can the security issues be considered truly solved with QKD deployment? QKD is range limited, slow, and expensive. It will not meet the requirements for data security to secure data affecting everyday life. 

Widely used public key encryption protocols are now menaced by quantum algorithms such as the Schor \cite{shor} and Grover \cite{grover}; and powerful quantum processors are still incipient.  Post-quantum deterministic algorithms have begun to be offered \cite{NIST} to mitigate the increasing worldwide tension in transmitting sensitive data.   And moving the game into unknown territory, quantum algorithms that can provide even greater threats are yet to be created. 

As protectors of data, post-quantum algorithms deterministic characteristics should cause concern. They are created by mathematical rules. In principle, rules can be explored, even if these currently are difficult to break. The issue is compounded when AI systems add computing power to breach confidential information. 
 Only transmitting systems with unconditional security proofs are guaranteed.  
 
 The achievement of data security for broad use will involve, pragmatically,  good security combined with practical aspects such as on-going affordability and speed.

The introduction of randomness into protocols for encryption or key distribution offers a possible venue for avoiding purely deterministic rules. At the same time, these could be designed to add value: mitigating costs, using standard telecommunication technologies and detectors, and eliminating range limitations by using standard amplifiers (not allowed for QKD).

The use of optical noisy channels to protect encryption started to appear \cite{ae,sh}. These noisy channels lower an attacker's ability to extract signals. This could give an edge for the legitimate users over the attacker by using protocols that give the users more efficiency to extract information from the noisy channel than what an attacker has: an informational advantage.

Similar ideas were introduced for key distribution over mesoscopic light intensity channels \cite{b,bg}. These are not yet commercially available and, compared with wireless technologies, the use of light channel (optical fiber) networks is expensive. There is, then, an ongoing effort to achieve  less expensive technologies.  

Along this idea of cost reduction, a "Digital Key Distribution Protected by Recorded Quantum Noise" (DKD) was reported in 2024 \cite{IEEE_2024}. Here, the inherent noise in an optical channel is substituted by digital noise, extracted from a (quantum) random bit generator. Could this all-digital system offers an equivalent security as the optical systems?

Protocols for transmission (TX), receiver (RX), and key Replenisher were developed and are usable in both systems, optical and digital. The Replenisher offers automated  key distribution without the need for couriers (messengers). 

Besides the creation of the quantum random bit generator, apps were also created to operate with these systems (optical and digital):  "Quantum Communicator", to encrypt general data, and "Quantum Talk" to encrypt voice with one-time pad protocol in real-time. These apps work in both optical \cite{bg} and digital systems \cite{IEEE_2024}. 

Crypto-analyses of these systems are not trivial and must differ due to the underlying tenets on which each is based. Analysis for optical channel requires quantum mechanical tools; analysis for digital one requires classical information theory.

This note calculates the security level of the digital system, to allow comparisons with security of the optical channel one \cite{bg}.

\section{The optical key distribution system}
The first detailed view of the discussed optical system for key distribution was given by Ref. \cite{b}. Optical signals in the optical fiber were phase modulated to carry information. The wavefunction $|\Psi_{\varphi}\langle$ for a phase $\varphi$  modulated coherent light beam of amplitude $\alpha$ in a fiber with transverse axis $x$ and $y$ can be written
\begin{equation}
   |\Psi_{\varphi}\rangle=
   \left|e^{-i \varphi/2} \frac{\alpha}{\sqrt{2}}\right\rangle_x 
   \otimes 
    \left|e^{i \varphi/2} \frac{\alpha}{\sqrt{2}}\right\rangle_y\:.
\end{equation}
Modulation like $\varphi=0$ and $\varphi=\pi$ could represent bits 0 and 1.

The density matrix representing a modulated state of light, for a general phase distribution $P_{\varphi}$ can be written
\begin{equation}
    \rho_{\varphi}=\frac{1}{L_{\varphi}}\int_{0}^{L_{\varphi}}P_{\varphi}|\Psi_{\varphi}\rangle \langle \Psi_{\varphi}|\:,
\end{equation}
where $L_{\varphi}$ is the space spanned by the phases.

Using projectors $\Pi_0$ and $\Pi_1$ ( $\Pi_0 + \Pi_1=\mathrm{I}$) over eigen-states,  the probability of the attacker, Eve, reading the signals in error is \cite{Hestrom}
\begin{equation}
P_e^E=\mathrm{Tr}\left[p_1 \Pi_0 \rho_1+p_0 \Pi_1 \rho_0   \right]\:,
\end{equation}
where $p_1$ and $p_0$ are a-priori probabilities to find states in $\rho_1$ or $\rho_0$.

The development of this reasoning guides to the choices of system parameters to reduce $P_e^E$ to desired levels to allow application of the Generalized Privacy Amplification (GPA) protocol for key replenishment without using couriers.

Ref. \cite{bg} details phase modulation for signal emission and phase demodulation at the detection for the optical system. 

This brief description demonstrates that a quantum treatment was given to the signals; the results are quite general.  

The next section analyzes the Digital Key Distribution system, a classical system, and apply classical information theory. Comparisons can then be made.

\section{Basic landscape for the Digital Key Distribution}

In 2024 a Digital Key Distribution Protected by Recorded Quantum Noise (DKD) was reported \cite{IEEE_2024}, as an alternative to the pure quantum system for key distribution due to practical aspects such as speed, affordable cost, no range limitation and broad usage. 

Quantum key distribution systems (QKD) offer unconditional security, creating a high bar for any competing system, and, even more, for classical systems. 

In QKD (e.g., BB84), bits are not sent from a location A to location B, instead the protocol creates the bits at the two different locations. In other words, random bits are not created in A and sent to B. Differently, DKD generates bits in A and send them to B with encoding and digital noise added.

The protection offered by \cite{IEEE_2024} during this information transfer rests on the true randomness associated with the generated bits and the classical protocols that explore the bit randomness’s. For this task, \cite{IEEE_2024} report on the protocols TX, RX, PA, and Replenisher. 

This note reports a detailed analysis of the system using elements of classical Information Theory.

The complete system is described to give the reader a full view of the problem.

\subsection{The Digital Key Distribution}
\begin{figure}
    \centering
\includegraphics[width=0.9\linewidth]{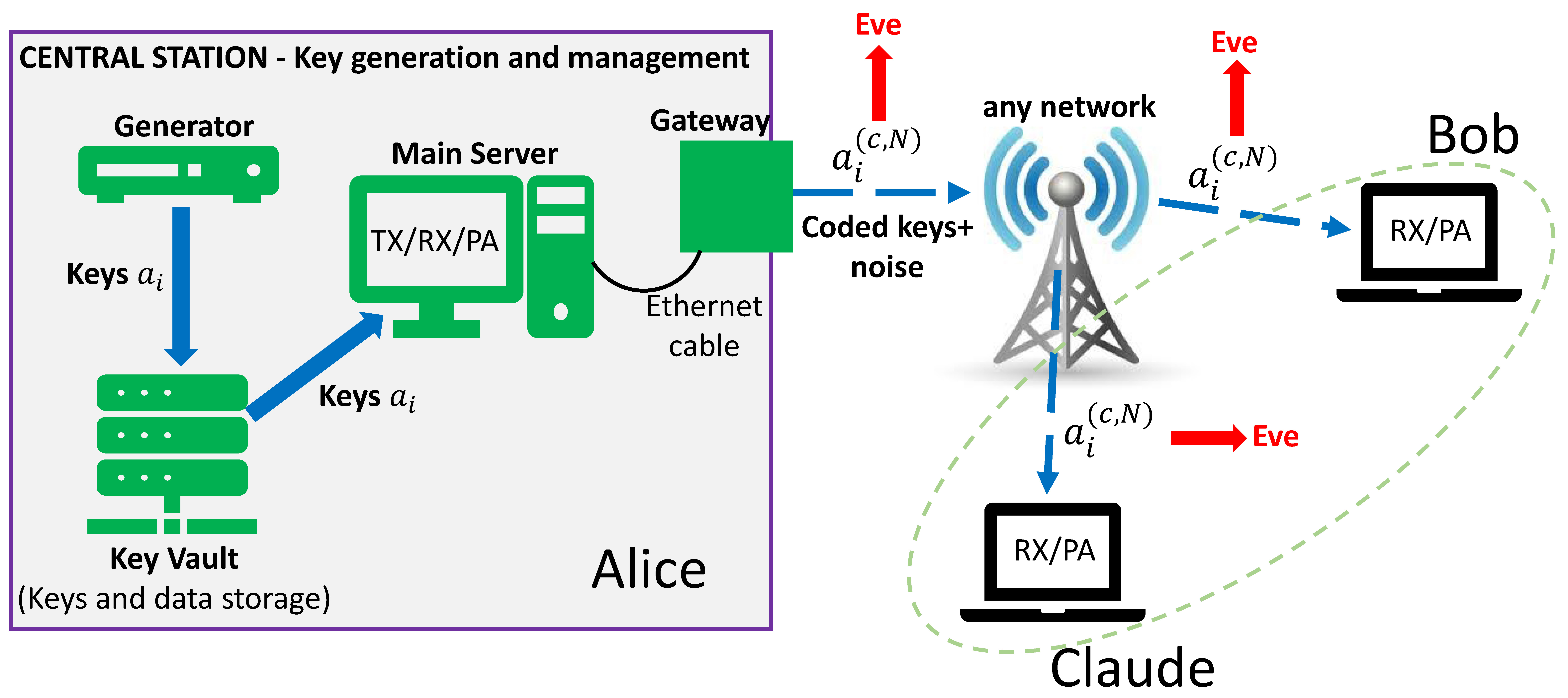}
    \caption{Central station for secure key distribution, using standard telecommunication channels. }
    \label{Network_attack}
\end{figure}

Fig.~\ref{Network_attack} shows a Central Station with a true random bit generator, key vault, and key (bit) server, and gateway. This is a simplified view of, e.g., a company management, a bank, or industry.

For key distribution, digital noise encoded signals are sent to users by generic telecommunication channels. In the figure, the Central station is nicknamed Alice. Two users, Bob and Claude, receive the signals sent by Alice. 

\underline{Sharing beforehand an identical set of encoding keys}, Bob and Claude receive raw key information from the Central Station in the stage TX, to distill final encryption keys after stages RX and PA.

It is assumed that in-transit communication can be accessed by attackers in any section of the network (even within a VPN network) but computers and servers are protected. It will be assumed that an attacker can extract the in-transit information perfectly.
Legitimate users of DKD would obtain the raw bits in two steps: 
\begin{enumerate}
    \item 	The transmission phase (TX) from a Central Station, where raw random bits (0,1)  from the generator are encoded by M bases (random numbers) and cloaked with random noise N before transmission, followed by transmission to the users using a VPN channel. Transmission batches are identified by hashing.
    \item	A receiving phase (RX), where the legitimate users decode the signals and filter the added noise, recovering the raw bits sent in a batch.
\end{enumerate}

After RX, a last step, Generalized Privacy Amplification phase (GPA), is to be performed,  where the number of potential leaks during TX are considered to be eliminated from the set {\it v}=(random bits, bases, noise), followed \cite{BB} by a randomization of {\it v} and reduction of a number of bits to a new set {\it u}, to define the final security level. 

These steps will be detailed along this note. 

\section{Transmission phase (TX protocol)}
\subsection{Encoding}
\begin{figure}
    \centering
\includegraphics[width=0.4\linewidth]{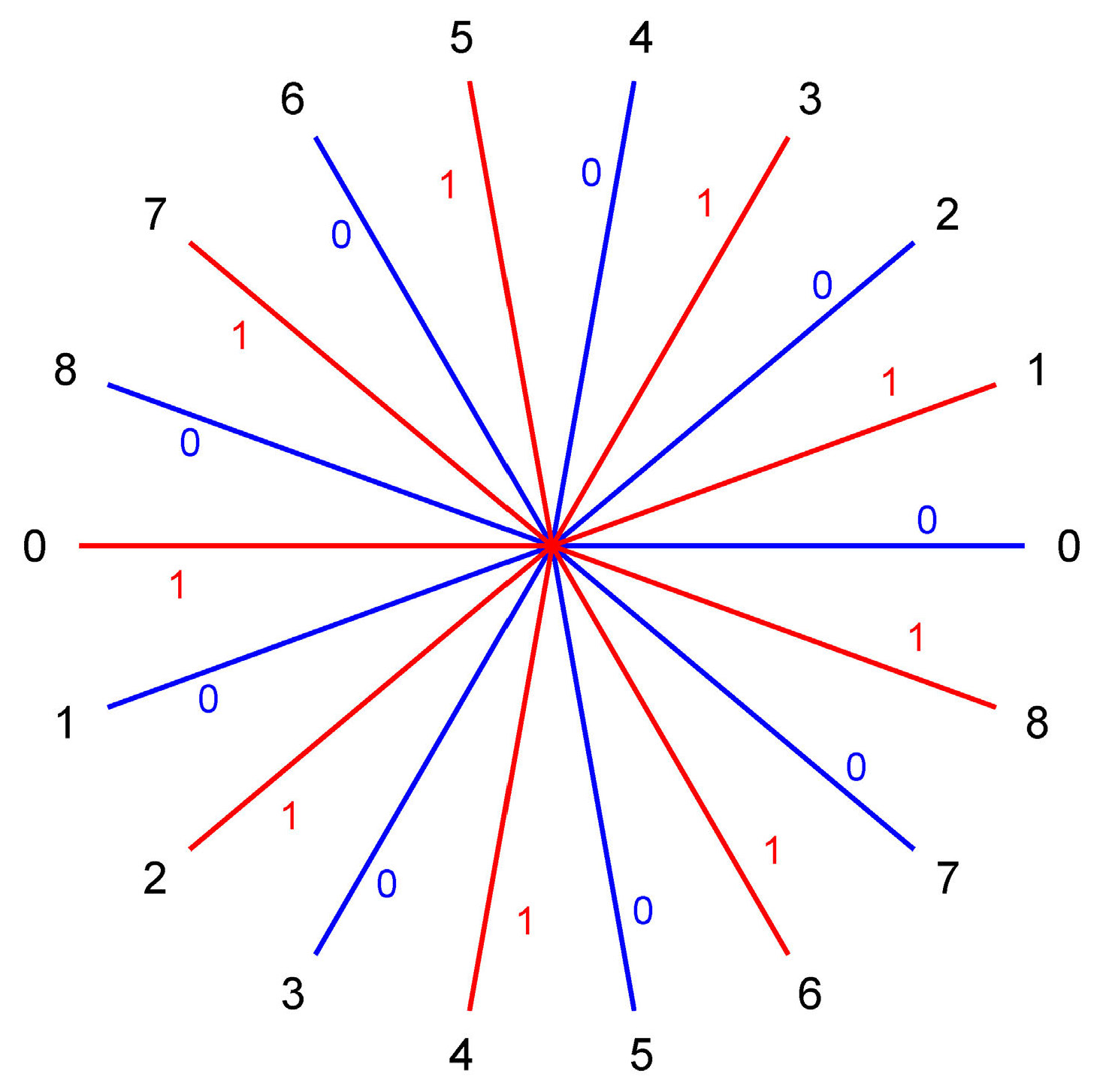}
    \caption{Illustration of bits (internal numbers) by bases (external numbers) in a encoding “wheel”. 
This illustration contains 9 bases. Practically, bases are given by $M=2^m$, with $m=6,8,10, \cdots$.}
    \label{wheel}
\end{figure}

The protocol starts by Alice acquiring $a$ bit sequence  $a\equiv a_{i=i,1,2, \cdots n}$  of random bits $a_{i} \in(0,1)$ from the physical random key (bit) generator. Each $a_i$ is encoded with one among $M$ random numbers $M=2^m$, where $m$ is the number of bits defining $M$. These $m$ bits defining $M$ are random. Each random number within $M$ defined by $m$ bits, is called a basis $b_i$ . The encoding function $\phi(i,M)$ is
\begin{equation}
\phi\left( i,M \right)=
\mathrm{Mod}\left[\left( b_i+\frac{M}{2}\times \mathrm{Mod}\left[b_i,2 \right]\right) ,M\right]
\end{equation}
This encoding function produces numbers with a separation distance $\frac{M}{2}$ between bits 0 and 1, depending on whether the basis $b_i$ is odd or even. The encoded bit $a_i$ is
\begin{equation}
{a_i}^{c}(M)=\mathrm{Mod}\left[\left(\frac{M}{2}a_i+ \phi\left( i,M \right) \right),M\right]\:,
\end{equation}
The $\mathrm{Mod}\left[,M\right]$ bounds the number space to $M$. 
Fig.~\ref{wheel} illustrates graphically the encoding adopted.
Under encoding, given a basis, there are two positions for a bit. 

The information $X$ available in the transmission channel that Alice sends to the users are sequences of the intertwined variables in $x_i\equiv (a_i,b_i,N_i)$.  
From Shannon’s Information Theory, the amount of information in a sequence $X=x_{i=1,2  \cdots n}$ is the entropy $H(X)$.
In the very first sequence (first batch), the values $b_i$ are shared physically by the users. Eve has no direct knowledge of these base bits.  This is done once. 

The protocol suite RX, PA should provide bases $b_i$  for the next batches.

\subsection{Noise}
The  true random bit generator extract bits from quantum fluctuations of an optical field. These are intrinsically different from pseudo random bits in that they were not created deterministically. Therefore, their random character are guaranteed by Nature. In other words, the bits are classical  but created by quantum noise and, consequently, no formation rule is involved.

Fig.~\ref{wheel} illustrates that nearest encoding  bases are separated by $1/M$ as shown in the encoding wheel. 

Noise cloaking is the addition of noise $N_i$  over each encoded bit $a_i^{(c) } (M)$ such that the amount of noise covers several “wheel spokes”:
\begin{equation}
    a_i^{(c,N)}(M)=a_i^{(c)}+N_i
\end{equation}
$N_i$ is created by sets of random bits generated. Call $N$ the number span defined by the set $N_i$. The amount of noise should cover less than $\frac{M}{2}$: $-\frac{M}{4}+1\leq N\leq\frac{M}{4}-1$, to allow bit recover by the legitimate users.

\subsection{Information pieces}
The information to be transmitted to the users in the first cycle of TX is $y_i=(a_i,b_i)$. However, the information on the transmission line, that can be explored by the attacker is $y_i={a_i}^{c,N}$, containing the raw bit, the coding basis $b_i$  and $N_i$.

Assuming that all information for the attacker is in the TX phase, her goal is to explore all signals $y_{i=1,2,  \cdots n}$ to obtain the encryption bits after the maximum information possible in TX is extracted, and the encryption bits after  steps RX and PA. 

$a_i^{(c,N) }$ are sent in batches or "cycles" with $i=1,2, 3  \dots n$.

Call $Y \equiv y_{1,2, \dots n}$. This contains all information available to Eve: the intertwined information elements, $a_i, b_i, N_i$, over which she can have a statistical knowledge.

After RX, from the knowledge of ${b_i}$ the users can obtain $a_i$ and $N_i$ as well.

\subsection{Numerical example of $a_i^{(c,N) }$}
A numerical example is presented to show details that may not be obvious from the equations.

\begin{figure}
        \centering
        \includegraphics[width=0.8\linewidth]{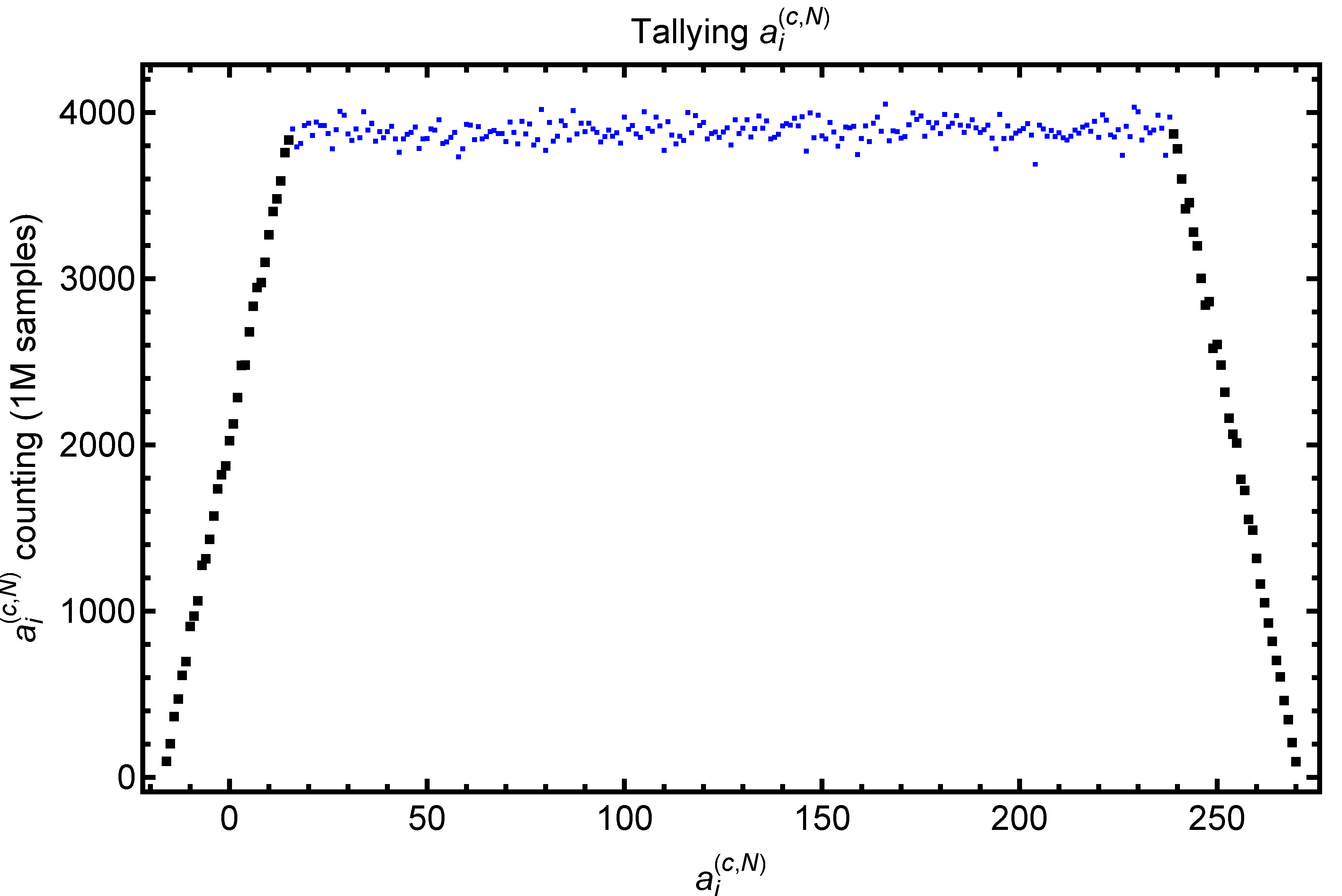}
      \caption{Tallying noisy encoded bits. The effect of the noise on the edges is shown by black points. The probability $p\left(a_i^{(c,N)}\right)$ of occurrences shows a middle region with uniform probability and the edges with probability linearly depending on the the number of edge points.}
        \label{Ta}
    \end{figure}

Let $M=2^8$, and $|N|=32=M/8$, going from -16 to +15 (32 values). Take $L=10^6$ random bits $a_i$ and 
$L$ random bases $b_i$.   Fig.~\ref{Ta}  shows the tally  of occurrences of $a_i^{(c,N)}$.

    Three regions can be identified in Fig.~\ref{Ta}. See Table 1. 
\begin{table}[htbp]
  \centering
  \textbf{Table 1 -- Ranges for the tallying of} $a_{i}^{(c,N)}$.\par\medskip
  \label{tab1}
  \setlength{\tabcolsep}{4pt}
  \begin{tabular}{|c|c|c|c|c|c|}
    \hline
    \multicolumn{2}{|c|}{\textbf{Lower edge}} &
    \multicolumn{2}{c|}{\textbf{Middle}} &
    \multicolumn{2}{c|}{\textbf{Upper edge}} \\
    \hline
    \textbf{from} & \textbf{to} & \textbf{from} & \textbf{to} & \textbf{from} & \textbf{to} \\
    \hline
    $-\dfrac{M}{\frac{|N|}{2}}$ &
    $\dfrac{M}{\frac{|N|}{2}} - 1$ &
    $\dfrac{M}{|N|/2}$ &
    $(M-1) - \left(\dfrac{M}{\frac{|N|}{2}} - 1\right)$ &
    $(M-1) - \dfrac{M}{\frac{|N|}{2}}$ &
    $(M-1) + \dfrac{M}{\frac{|N|}{2}} - 1$ \\
    \hline
    \multicolumn{2}{|c|}{{\renewcommand{\arraystretch}{1}\begin{tabular}{@{}c@{}}\textbf{Number of points,}\\ \textbf{including zero}\end{tabular}}} &
    \multicolumn{2}{c|}{{\renewcommand{\arraystretch}{1}\begin{tabular}{@{}c@{}}\textbf{Number of points,}\\ \textbf{excluding zero}\end{tabular}}} &
    \multicolumn{2}{c|}{{\renewcommand{\arraystretch}{1}\begin{tabular}{@{}c@{}}\textbf{Number of points,}\\ \textbf{including zero}\end{tabular}}} \\
    \hline
    \multicolumn{2}{|c|}{32} &
    \multicolumn{2}{c|}{223} &
    \multicolumn{2}{c|}{32} \\
    \hline
  \end{tabular}
\end{table}

\section{Receiving phase (RX protocol)}

In the first cycle, Bob and Claude know the sequence $b_{i=1,\cdots n}$ encoding the bits. After receiving a sequence  ${a^{(c,N)}}_{i=1,2   \cdots n }$ they subtract the encoding function:
\begin{equation}
    \Delta_i(M,N_i)=  a_i^{(c,N)}(M)-\phi(i,M)\:.
\end{equation}
$\Delta_i(M,N_i )$ contains the information $a_i$ but superposed with noise $N_i$. The amount of noise added $|N|$ was set to allow the users to discard the noise by filtering and recover the original raw bits $a_i$:
\begin{equation}
    a_i^{(\mathrm{recovered})}=If\left[\left( -|N|   \leq   \Delta_i(M,N_i)\leq|N| \right),0,1\right]\:.
\end{equation}
In other words, signals inside the indicated interval are bits 0, and outside are bits 1.

After this filtering, the users now share the information $X=\left(a_{(i=1,2  \cdots n)}  ,b_{(i=1,2  \cdots n)} \right)$. With knowledge of $b_i$ they could also get the amount of noise $N_i$ if desired.

Eve cannot apply this decoding because she lacks the bases information, and she also does not know the amount of noise added to any $i^{th}$ encoded signal. She cannot get the signal $X$ using the procedures used by the legitimate users. 

\underline{What information $t_{\mathrm{leak}}$ can  Eve  get at this TX stage? }

$t_{\mathrm{leak}}$ can be calculated from Information Theory whenever signals $y_i$ are obtained.  The amount of (statistical) information $t_{\mathrm{leak}}$  is given by the Mutual Information function $I(X;Y)$. This gives the amount of information that could be obtained from $X$ once $Y$ is known.

After the RX phase, on the legitimate user side,  the Generalized Privacy Amplification protocol (GPA) is applied to decrease the statistical information $I(X;Y)$ that an attacker could obtain from the transmitted noisy coded signals.

Eve wants to achieve a similar knowledge as the legitimate users about 
\begin{equation*}
    {\it v}=\mathrm{(random bits, bases, noise)}
\end{equation*}
 and about the randomization giving ${\it u}$. Only after obtaining ${\it u}$, Eve will succeeded in breaking confidentiality from any \underline{encrypted} data. Unless, of course, the described GPA procedure fails to be applicable in this case.

\section{Generalized Privacy Amplification }
Applying the Generalized Privacy Amplification demand basic elements of Information Theory \cite{MacKay}: the Information Entropy $H(X)$ and the Conditional Entropy $H(X|Y)$ of the information bits $X$, giving the knowledge of $Y$ (the bits in the transmission channel). 

This section details these calculations. One of the quantities of interest is amount of information that Eve can obtain, $t_{\mathrm{leak}}\equiv I(X;Y)$. In other words, how \underline{many} bits of information she obtains from $X$ once $Y$ is known.

\subsection{Calculation of $I(X;Y)$}

From Information Theory,
\begin{equation}
\label{I}
I(X;Y)=H(X)-H(X|Y)\:.
\end{equation}
$H(x)$ is the Entropy associated with the information $X=\left(a_i,b_i, N_i  \right)$ present in the transmitting channel. For example, for one bit, $\log_2 M$ encoding bits, and $\log_2 |N|$ noise bits:
\begin{equation}
\label{HX}
   H(X)=1+\log_2 M+\log_2 |N|\:.
\end{equation}

$H(X|Y)$, the Conditional Entropy of $X$ is the average, over $y_i$, of the Conditional Entropy of $X$ given $y_i$. It measures the average uncertainty that remains about $x_i$ when $y_i$ is known:
\begin{equation}
H(X|Y)=\sum_{y_i\in \mathcal{A_Y}} p(y_i)
\left[ \sum_{x_i\in \mathcal{A_X}} p(x_i|y_i) \log_2 \frac{1}{p(x_i|y_i)}
\right]
\:.
\end{equation}
Calculating 
\begin{equation}
H(X|y_i)= \sum_{x_i\in \mathcal{A_X}} p(x_i|y_i) \log_2 \frac{1}{p(x_i|y_i)}
\:.
\end{equation}
demands the knowledge of $p(x_i|y_i)$. 
For each $y_i={a}_i^{(c,N_i}$ there are $\mathcal{ N}_y$ possible noise levels. Therefore, the conditional probability $p(x_i|y_i)$ is
\begin{equation}
p(x_i|y_i)=\frac{1}{\mathcal{ N}_y}\:.
\end{equation}
$H(X|y_i)$ needs $p(x_i|Y_i)$. The Bayes Theorem can be used:
\begin{equation}
\label{Bayes}
p(x_i|y_i)=\frac{p(y_i|x_i)p(x_i)}{p(y_i)}\:.
\end{equation}

Space $\mathcal{A_X}$: it contains $2\times M$ possible values for $x_i$ (two for each basis), uniformly distributed. Thus, 
\begin{equation}
p(x_i )=\frac{1}{2\times M}\:.
\end{equation}

Space $\mathcal{A_Y}$: 
\begin{enumerate}
\item Each $y_i$ in the middle range have uniform probability $p(y_i)$, each with ${\mathcal{N}}_y=|N|/2$ possible values.
\item 
At the edges the probability $p(y_i )$ is not uniform but each has   $|N|/2$ possible values. 
\item 
Due to the two possible values of $x_i$ for each coding basis, the actual number of possible values for $p(y_i)$ for the middle region must be multiplied by 2:  $2\times {\mathcal{N}}_y=|N|$.
\item 
Probability values at the lower edge is not uniform but proportional to the number of points at each index $i$, as seen from Fig.~\ref{Ta}.
\end{enumerate}

The Sum Rule gives
\begin{equation}
p(y_i)=\sum_{x_i}p(y_i|x_i)p(x_i)=\sum_{x_i}\frac{1}{|N|}\frac{1}{2\times M}=\frac{1}{|N|}\frac{1}{2\times M}{\mathcal{N}}_y\:.
\end{equation}
The calculated parts lead to $H(X|y_i)$:
\begin{equation}
    H(X|y_i)= \sum_{x_i\in \mathcal{A_X}} p(x_i|y_i) \log_2 \frac{1}{p(x_i|y_i)}=\log_2 {\mathcal{N}}_y \:.
\end{equation}
Summing $ H(X|y_i)$ over $\mathcal{A_Y}$ gives
\begin{equation}
    H(X|Y)=\sum_{y_i\in \mathcal{A_Y}} p(y_i)\times \log_2 {\mathcal{N}}_y=
    \frac{1}{|N|} \frac{1}{2\times M}\sum_{y_i\in \mathcal{A_Y}}{\mathcal{N}}_y\times \log_2 {\mathcal{N}}_y\:.
\end{equation}
The term $\sum_{y_i\in \mathcal{A_Y}}{\mathcal{N}}_y\times \log_2 {\mathcal{N}}_y$ should be calculated with specific and different numbers for the middle points of the tally and the edges. Number $k$ of points for each $y_i$ and range should be counted, not specific $i$ indexes: 
${\mathcal{N}}_y=2 \times k$. Therefore,
\begin{equation}
    H(X|Y)=\sum_{y_i\in \mathcal{A_Y}} p(y_i)\times \log_2 {\mathcal{N}}_y=
    \frac{1}{|N|} \frac{1}{ M}\sum_{k\in \mathcal{A_Y}}k\times \log_2 2 k\:.
\end{equation}

\subsubsection{Conditional entropy for middle points.}

For middle points, 2 points $y_i$ must be counted for each $x_i$. Furthermore, the number of points for each $y_i$ is fixed and equal to $|N|$ (=32 in the numeric example).
\begin{equation}
\label{mid}
    H(X|Y)_{\mathrm{middle}}=
    \frac{1}{|N|} \frac{1}{M}\sum_{k=1}^{
    \genfrac{}{}{0pt}{}{\mathrm{Number\ of}}{\mathrm{middle\ points}}
    }|N|\times \log_2 (2 |N|)\:.
\end{equation}

\subsubsection{Conditional entropy for edge points.}
For edge points, occurrences are equal to the number $k$ of ${a_i}^{(c.N)}$ points. See Fig.\ref{Ta}.
\begin{equation}
\label{edges}
    H(X|Y)_{\mathrm{edges}}=2 \times 
    \frac{1}{|N|} \frac{1}{ M}\sum_{k=1}^{{
    \genfrac{}{}{0pt}{}{\mathrm{Number\ of}}{\mathrm{lower\: edge\ points}}
    }}k\times \log_2 (2 k)\:.
\end{equation}
Lower edge and upper edge have equal counts, justifying the factor 2 in Eq.(~\ref{edges}).

\subsubsection{Conditional entropy.}
The full conditional entropy is then
\begin{equation}
      H(X|Y)= H(X|Y)_{\mathrm{middle}}+ H(X|Y)_{\mathrm{edges}}\:.
\end{equation}
Generalizing the limits in the summations:
\begin{equation}
\label{HXYgen}
      H(X|Y)= \frac{1}{M}\sum_{k=1}^{M-(|N|+1)}\log_2 2\times |N|+ 
\frac{2}{M |N|}\sum_{k=1}^{|N|}k \log_2 2\times k
\:,
\end{equation}
and performing the indicated sums: 
\begin{align*}
\label{gen3}
     &H(X|Y)=\\ &\frac{12 |N|^2 \zeta ^{(1,0)}\left(-1,\frac{4 M}{|N|}+1\right)+12 |N|^2 \log_e (\mathrm{Glaisher})+96 M^2 \log_e (2)+24 M |N| \log_e
   (2)-|N|^2}{6 M |N|^3 \log_e (2)}+\\ &\frac{\left(-\frac{4 M}{|N|}+M-1\right) \log_e (2 |N|)}{M \log_e (2)}\:,
\end{align*}
where Glaisher$\simeq 1.282427129100.$

For the numerical example ($M=256, |N|=32$) being analyzed:
\begin{align*}
      &H(X|Y)= \frac{1}{256}\sum_{k=1}^{223}\log_2 2\times 32+ \frac{2}{256}\sum_{k=1}^{32}\frac{k}{32}\log_2 2\times k = \\
      &5.22656+0.683458\:.
\end{align*}
Sum limits are specified by Table~\ref{Ta}.

Specific occurrences of points at the distribution edges or middle part of Fig.\ref{Ta} depend on the statistical mixing of $x_i$, $b_i$, and $N_i$.

\subsubsection{$I(X|Y)$ plot.}

\begin{figure}
    \centering
    \includegraphics[width=0.8
    \linewidth]{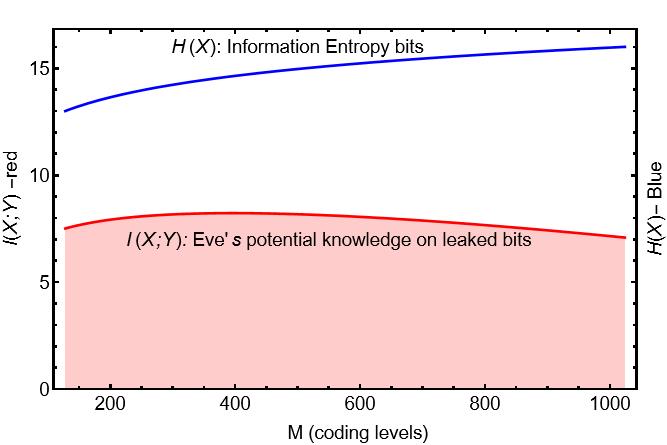}
        \caption{(Left axis, red plot:) Mutual Information $I(X;Y)$, or number of bits potentially leaked during the transmission phase TX. (Right axis, blue plot:) Information Entropy H(X).}
    \label{pHXII256}
\end{figure}
Fig.~\ref{pHXII256} shows a numerical example where $|N|=32$ noise levels and that for any number of coding levels $M$ the attacker obtains, statistically,  roughly half of the information bits. 

As Ref. \cite{IEEE_2024} shows, the legitimate users can obtain all information transmitted in the RX stage. Eve, on the other hand is able to extract (statistically) $I(X;Y)$ bits from the transmitted signals.

Looking at the specific numeric case for $M=256$ and $|N|=32$ and using Eqs. (\ref{HX}) and (\ref{HXYgen}):
\begin{equation}
    I(X;Y)=H(X)-H(X|Y) =8.08998\:,
\end{equation}
and
\begin{equation}
    H(X) =14\:.
\end{equation}
The number of bases is $\log_2 M=8$.

\underline{This reveals that the attacker obtains more bits than the number of base bits}.

\subsection{The bottleneck}

For GPA, after a batch of $n$ signals sent, the legitimate users can construct the vector \begin{equation*}
    {\it v}=\left({a_{i=1,2,  \cdots  n}, b_{i=1,2,  \cdots  n},N_{i=1,2,  \cdots  n}}\right)\:.
\end{equation*}
For each $a_i$ bit there are $\log_2 M$ basis bits and $\log_2 |N|$ noise bits.
${\it v}$ can be written merging all bits as a single vector with no partitions.

Applying the GPA protocol demands some basic steps, starting by subtracting from the transmitted signals the statistical number of bits obtained by Eve, $t_{\mathrm{leak}}$ as given by the Mutual Information $I(X;Y)$. This first step can be seen as creating a shorter vector ${\it u}$, derived from ${\it v}$, where randomization of the components is also introduced, for example, by
\begin{equation}
    {\it u}=T.{\it v}\:,
\end{equation}
and $T$ is a Toeplitz matrix.

\underline{ Creation of this reduced ${\it u}$ could lead to a renew cycles \textbf{if} the amount of information} \underline{ acquired by Eve does not forbid the refreshing of new basis for the next cycle}. 

The Information Entropy $H(x)$ is composed of  one raw bit  $(a_i)$ plus the bits $m$ forming one basis for the raw bit, plus the bits composing the noise $|N|$: $\log_2 |N|$.
The Mutual Information $I(X:Y)$ express how many of these transmitted bits have been acquired by Eve.

\underline{It is crucial to keep cycles of sending bits that $I(X;Y)$ cannot be greater than}

  \underline{ the number of a new of bits $m$ necessary to create a new encoding basis}.

In the numeric example shown, 
$ I(X;Y)=8.08998 $ and $H(X)=14$.

Strictly, this invalidates the idea of a secure key Replenisher discussed in Ref. \cite{IEEE_2024}, because after subtraction of $t_{\mathrm{leak}}=I(X;Y)$ from $H(X)$ only 5.91002 bits are left. This is not enough to keep even the bases refreshing needed to a new cycle. The GPA protocol \textbf{cannot} proceed. 

\underline{Key Replenishment cannot occur in this digital system}.

It should be emphasized that this demonstration only analyzed the statistical aspects. It did not tackle the reconstruction of the information sent $(a_i,b_i,N_i)$ by the hacker. This decoding can be tackled by different techniques such as marginal leakages and chain rules, linear cryptanalysis, and others. However, our conclusion does not rely on such particularities but is general.

\section{Conclusion}
The large amount of leakage, $t_{\mathrm{leak}}$,  in the digital system invalidates the achievement of a Replenisher protocol for key renewal without couriers in the digital key distribution, as described in \cite{IEEE_2024}. To achieve the Replenishment stage, the complete GPA protocol should be applied but the analyzed system cannot achieve the bit reduction phase of the protocol.

On the other hand, for the optical key distribution system, the attacker is frustrated by the quantum noise in the carrier channel and the full GPA protocol can be applied and key Replenishment is possible. The quantum aspects involved in the optical system indicates its quantum resistance.

\end{document}